\documentclass[aps,prb,reprint,amsmath,amssymb]{revtex4-2}
\usepackage{graphicx,xcolor}
\usepackage{iftex}
\definecolor{sea}{HTML}{006978}
\definecolor{ink}{HTML}{102D40}
\usepackage[unicode,colorlinks=true,linkcolor=sea,citecolor=sea,urlcolor=sea]{hyperref}

\newcommand{\bodytype}{\fontsize{10}{11.95}\selectfont}
\newcommand{\zncompact}{\fontsize{10}{11.7}\selectfont}
\newcommand{\smtype}{\fontsize{9}{10.8}\selectfont}
\newcommand{\znstartpage}[2]{\ifnum#1>1\clearpage\fi
\pdfbookmark[0]{#2}{p#1}
\noindent\hbox to\linewidth{\color{sea}\sffamily\fontsize{8.6}{11}\selectfont
\textbf{ZnSe \enspace / \enspace RHEED}\qquad #2\hfil
 PREPRINT\qquad \textbf{#1\enspace / \enspace 12}}\par
\vspace{3pt}{\color{sea}\hrule height .65pt}\vspace{10pt}\noindent\ignorespaces}
\newcommand{\znhalf}[1]{\begin{minipage}[t]{.482\linewidth}\vspace{0pt}\bodytype
\setlength{\parindent}{1.35em}\setlength{\parskip}{2.8pt}
\setlength{\abovedisplayskip}{4pt}\setlength{\belowdisplayskip}{4pt}
\setlength{\jot}{2pt}\emergencystretch=1.6em
#1\par\end{minipage}}
\newcommand{\znpair}[2]{\par\noindent\znhalf{#1}\hfill\znhalf{#2}\par}
\newcommand{\znhead}[1]{\par\addvspace{7pt}{\color{ink}\sffamily\bfseries\fontsize{11.2}{13.6}\selectfont\noindent#1\par}\nobreak\vspace{1.8pt}\noindent\ignorespaces}
\newcommand{\znsub}[1]{\par\addvspace{5pt}{\color{sea}\sffamily\bfseries\fontsize{9.6}{12.2}\selectfont\noindent#1\par}\nobreak\noindent\ignorespaces}
\newcommand{\znpic}[5]{\par\noindent\begin{minipage}{\linewidth}
\centering\includegraphics[width=#1\linewidth,height=#2pt,keepaspectratio]{#3-en.png}\par
\vspace{4pt}\raggedright\smtype\refstepcounter{figure}\label{fig:#4}
{\sffamily\bfseries\color{sea}FIG.~\thefigure.}\enspace#5\par\end{minipage}\par\vspace{6pt}}
\newcommand{\speed}{\,\mathrm{px}/{}^\circ}
\hypersetup{pdftitle={Tracking individual Kikuchi lines in RHEED during azimuthal rotation of ZnSe},pdfauthor={Lumou Weng, Zhenhan Zhang, Xiaofei Qu, Gan Wang}}

\begin{document}
\onecolumngrid
\pagestyle{empty}
\raggedbottom
\znstartpage{1}{Two moving Kikuchi lines}
{\centering\color{ink}\bfseries\fontsize{16.4}{21}\selectfont
 Tracking individual Kikuchi lines in RHEED\\during azimuthal rotation of ZnSe\par}
\vspace{6pt}
{\centering\smtype{\bodytype Lumou Weng, Zhenhan Zhang, Xiaofei Qu, and Gan Wang$^{*}$\par}
Department of Physics, Southern University of Science and Technology, Shenzhen 518055, China\par
$^{*}$Corresponding author: \href{mailto:wangg@sustech.edu.cn}{wangg@sustech.edu.cn}
\par}
\vspace{5pt}
{\zncompact\noindent\textbf{Abstract.}\enspace
 Our earlier segmentation method located regions likely to contain Kikuchi lines in reflection high-energy electron diffraction (RHEED) patterns. To resolve overlapping ridges within a region, we follow their motion as a ZnSe specimen rotates. Steeper lines generally move farther along their normals for a given rotation. We model this dependence by projecting a common horizontal shift onto each normal. We estimated the shift per degree from 25 tracks in the first scan. We then selected additional ridges with sustained motion and positive local contrast. We required each to recur at matching azimuths in the second scan. For these 35 tracks, the coefficient of determination for predicted normal velocities was $R^2=0.993$. At matching azimuths in scans three and four, we compared each line with positions two pixels to either side along its normal. Of the 60 tracks, 44 were brighter than both flanks in both scans. The tracks cover a subset of the visible lines. Their positions and inclinations could constrain fits to calculated Kikuchi bands and guide automated RHEED analysis.\par}
\vspace{7pt}
\znpic{.985}{187}{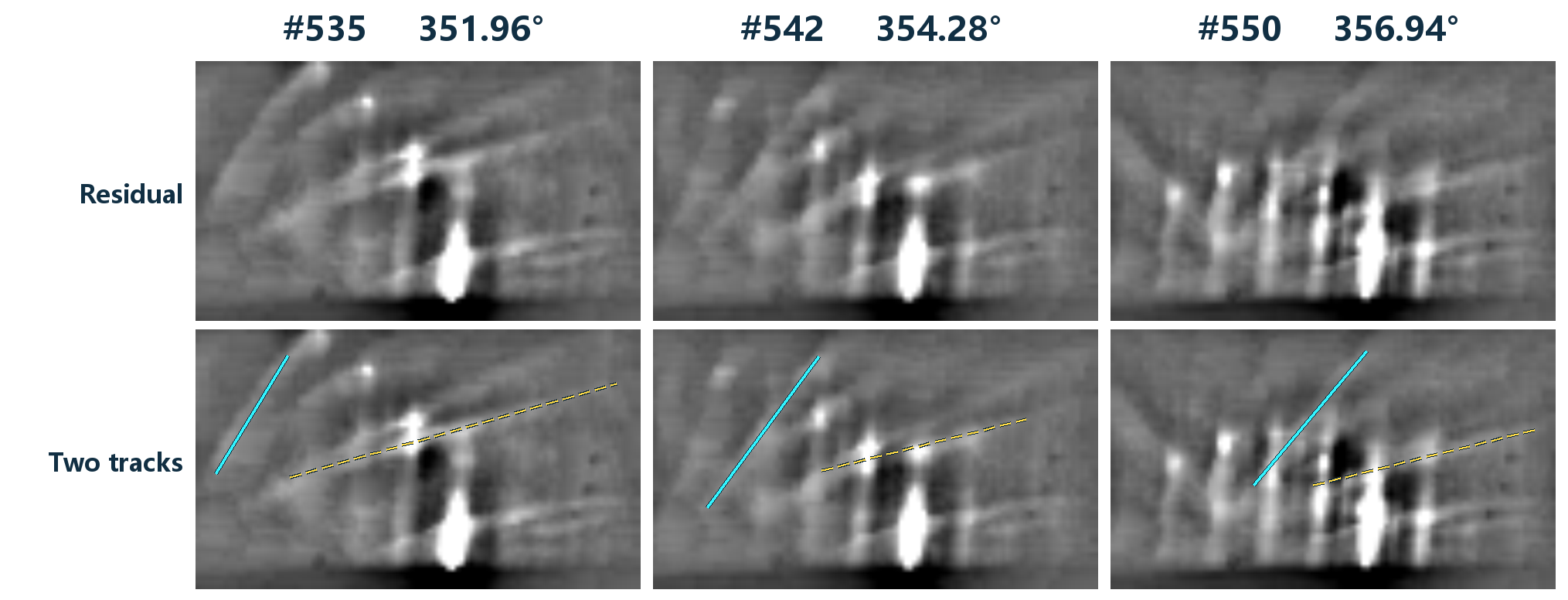}{pair}{Two Kikuchi lines during rotation of ZnSe. Top: background-subtracted images ($96\times56$ pixels). Bottom: two interpolated tracks. Over $4.97^\circ$ the steep line (solid cyan) and the shallow line (dashed yellow) move 26.2 and 8.2 pixels along their normals. Some visible lines remain undetected. Figure~\ref{fig:compare} shows all retained tracks. Adapted from Turowski and Wojnar \cite{data} (CC BY 4.0), sequence \texttt{P110521A\_1h\_306d}. Frames 535, 542 and 550 (zero-based within this sequence) correspond to \texttt{frame002140}, \texttt{frame002168} and \texttt{frame002200} in the published index.}
\znpair{
\znhead{I. Kikuchi lines in a single frame}
Diffusely scattered electrons diffract to form Kikuchi lines. Their shape depends on the screen geometry \cite{horio}. In the top row of Fig.~\ref{fig:pair}, the shallow ridge is difficult to distinguish where it crosses bright vertical diffraction streaks.

Thresholding can split a faint ridge. A straight-line Hough transform can identify aligned pixels along a short arc, but pixels from different features can also align.

Our earlier segmentation method allows diffraction streaks and Kikuchi regions to overlap \cite{weng}. On the left of frame 542 in Fig.~\ref{fig:compare}, one region contains two ridges of different inclinations. Measuring each inclination requires tracing the corresponding ridge through the intersection.
}{
\znhead{Tracking individual lines during rotation}
As ZnSe rotates, the shallow ridge in Fig.~\ref{fig:pair} fades on one side of a streak and reappears on the other. Positions and inclinations in adjacent frames help us trace its path.

Prior work inferred azimuth from single frames or short sequences \cite{khaireh,cdte,transfer}. We track individual lines at known azimuths in the ZnSe data of Turowski and Wojnar \cite{data}.

Fading at one end shifts the visible midpoint along a ridge. We therefore locate a line by its signed perpendicular distance from the image center. In Fig.~\ref{fig:pair}, the steep line moves about three times as far along its normal as the shallow one. Figure~\ref{fig:motion} tests a common horizontal shift projected onto each normal.
}

\znstartpage{2}{From locating regions to tracking individual lines}
\znpic{.95}{326}{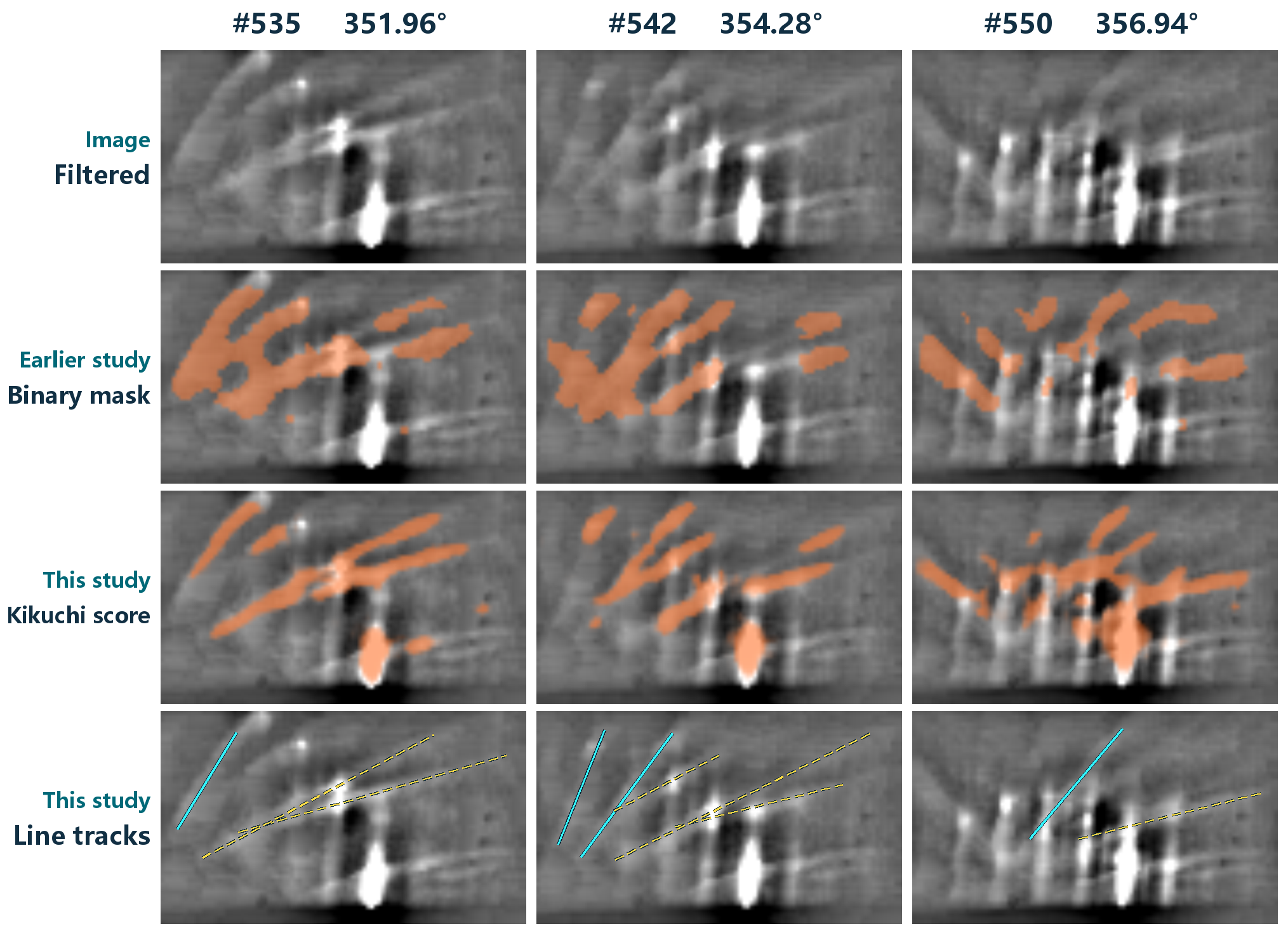}{compare}{Columns show frames 535, 542 and 550 from Fig.~\ref{fig:pair}. At the left of frame 542, a single orange region in row two covers parts of two lines in the bottom row: a steep cyan line and a short yellow branch. Row one shows the background-subtracted images used as the backdrop throughout. Row two shows the binary mask from our earlier work. In row three, a different network marks likely Kikuchi lines in orange, with darker orange indicating higher scores. In the bottom row, yellow dashes mark tracks from the first search (25 used to estimate the horizontal shift); solid cyan lines mark those from the second search (35 used to check the predicted velocities). Source as in Fig.~\ref{fig:pair}.}
\znpair{
\znhead{Multiple ridges in one segmented region}
On the left of frame 542, two ridges merge into a single orange region in the mask. By frame 550 this region has split in two. Local fading can also split a single ridge into several regions.

The short yellow branch is distinct from the long, shallow line in Fig.~\ref{fig:pair}. To quantify the overlap between the masks and the tracks in frame 542, we sampled 35 equally spaced points along each of the two lines in that figure. We excluded three points at each end and examined the nearest pixel at each remaining point. All four models from our earlier study covered all 29 points on the steep line and 11, 20, 19 and 17 on the shallow line, respectively. The tracks determine the sampling positions.
}{
\znhead{Segmentation-guided search for line segments}
Row two is for comparison only. In row three, a different network guides the search. We search the background-subtracted images for segments brighter than their flanks, giving more weight to those marked in deeper orange. We then match segments by position and tilt across frames. Both networks use images before background subtraction.

We reused the four models trained on laboratory images in our earlier study with different random seeds. Row two shows the first run. With a common intensity scale, we resized to $256\times149$, padded to a square, applied a threshold of 0.45, removed the padding and restored the image size by nearest-neighbor sampling \cite{weng}. All four models marked regions in all 1,083 frames. At least one retained track was present in 878 of these frames. The other 205 may still contain visible lines.
}
\znsub{Geometric constraints on diffraction calculations}
{\bodytype\noindent Two candidate planes may project to nearly the same line at one azimuth. As the specimen turns, their predicted positions and inclinations may diverge. The measured tracks could distinguish between them.\par}

\znstartpage{3}{Recordings and segment extraction}
\znpic{.95}{180}{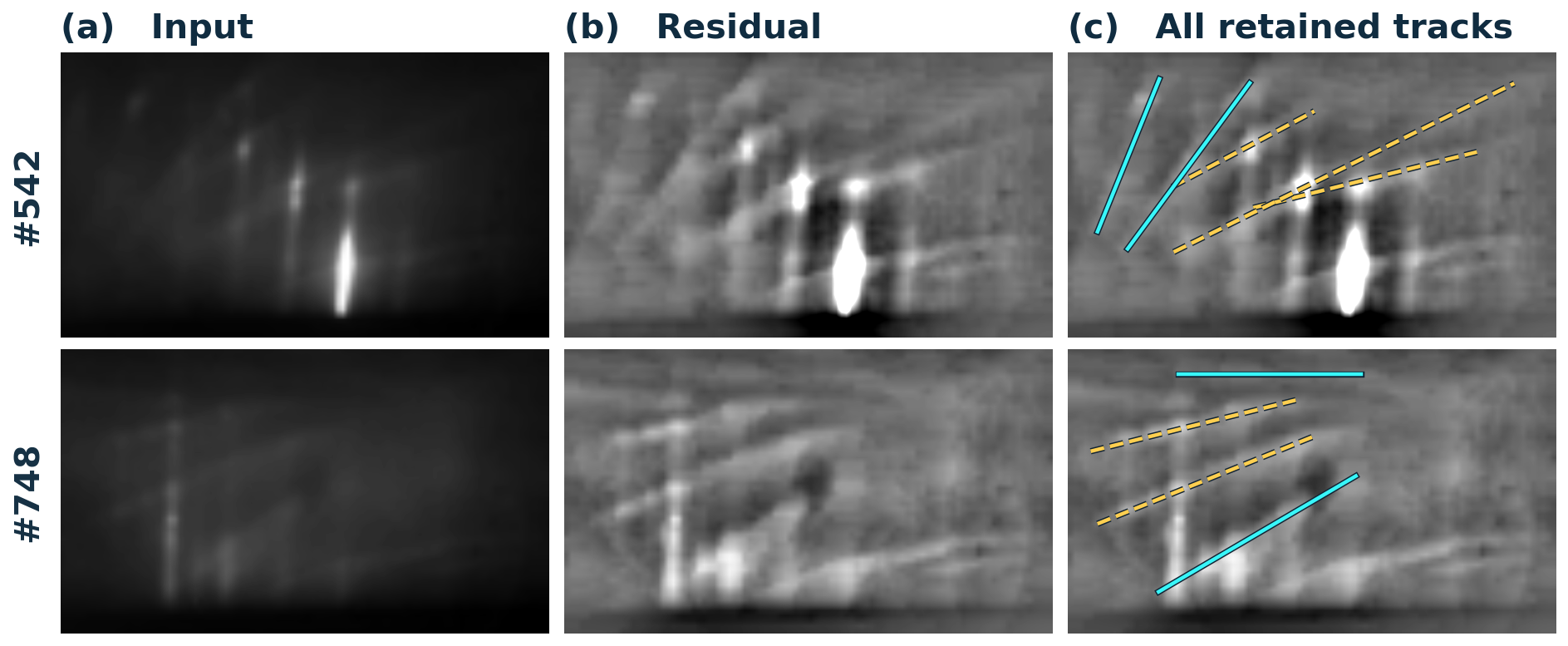}{coverage}{\textbf{A ridge at lower right in frame 748 remains untracked.} From left: original image, background-subtracted image and all retained tracks: five in frame 542 and four in 748. Yellow dashes show the first search (initial set), solid cyan lines the second (additional set). Panels (b) and (c) use the same intensity scale to display both tracked and untracked ridges. See Appendix~\hyperref[app:movie]{B} for a full turn. Images adapted from Turowski and Wojnar \cite{data}, CC BY 4.0.}
\znpair{\zncompact
\znhead{II. Four azimuthal scans of one specimen}
We analyze specimen P110521A from the public ZnSe/GaAs(111)A dataset \cite{data,transfer}. The substrate has a $5^\circ$ miscut towards $[\bar{1}\bar{1}2]$. The four scans labeled 1~h, 2~h, 3~h and 4~h in the archive contain 1,083, 1,084, 1,087, and 1,083 frames, respectively.\par
The archive samples every fourth camera frame and resizes a $792\times462$ green-channel crop to $96\times56$ by bicubic interpolation. All pixel distances refer to the latter grid. We recover normalized intensities from the stored values $z$ as $I=0.08064z+0.15267$. One gray-level unit (DN) corresponds to $1/255$ of this intensity scale.

The recorded azimuth $\phi$ uses an operator-selected $[1\bar{1}0]$ reference and a frame-index increment of approximately $0.332^\circ$. The dataset authors aligned video references within a growth run \cite{transfer}. We retain the full $360^\circ$ labels. Folding by $120^\circ$ is appropriate for their symmetry-reduced regression target, but would merge distinct views in a test of detector coordinates on a miscut specimen.
\znsub{Roles of the four recordings}
We linked segments of the same ridge across frames of the first scan to form a track. The first pass used that scan alone. The second pass also required contrast to recur at matching azimuths in the second scan. We measured intensity at the first-scan coordinates in the third scan. After analyzing these results, we repeated the measurement in the fourth scan. All four scans belong to the same specimen and were used in method development.
}{\zncompact
\znhead{Network scores in the segment search}
We trained a separate U-Net variant on graded streak and Kikuchi labels. When we fixed the network weights, our laboratory collection contained 273 annotated images. Grade one allows for boundary uncertainty. Higher grades mark the feature itself. At each grade threshold, the segmentation loss averages binary cross-entropy over supervised positives and negatives separately, weighting the two means equally when both exist. We use the outputs for grade two or higher: $P_S$ for streaks and $P_K$ for Kikuchi lines.
Darker orange in row three of Fig.~\ref{fig:compare} indicates a higher Kikuchi score. We scale intensities to the 0.3 and 99.98 percentiles of the first scan, enlarge fourfold and pad vertically to a square. After unpadding we average logits in $4\times4$ blocks before applying a sigmoid.
\znsub{Locating segment endpoints}
A five-pixel horizontal opening $\mathcal O$ suppresses narrow vertical streaks. From $J=0.25I+0.75\mathcal O(I)$ we subtract its Gaussian blur (standard deviation: 4 pixels). Samples brighter than both flanks receive greater weight where the Kikuchi score is high. Unequal flank intensities or a high streak score reduce this weight. We retain the contiguous segment with the highest total score (Appendix~A).
\znsub{Intensity range}
For filtering and image comparison we clip the first scan to $[0,1]$. In later scans we retain values just outside that range after resampling. All background-subtracted images use the same black and white levels, $-0.047$ and 0.062.
}

\znstartpage{4}{Measuring normal displacement}
\znpic{.985}{186}{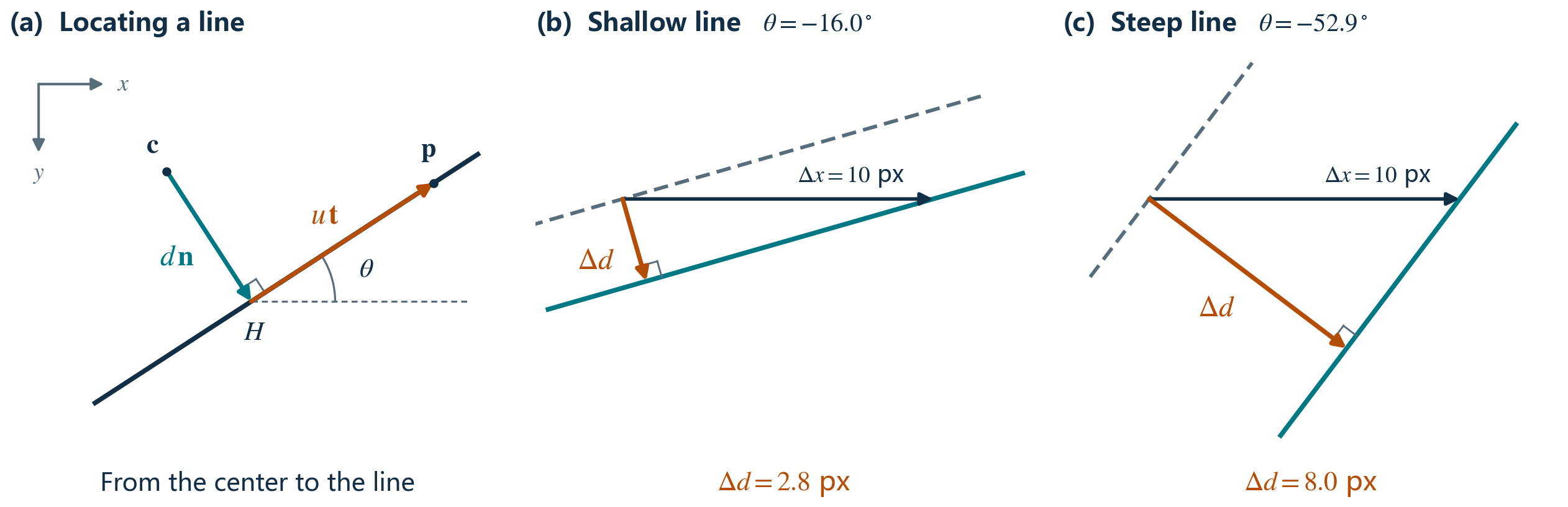}{projection}{Geometry of the measurement. (a) The perpendicular from the image center $\mathbf c$ meets the line at $H$. $\mathbf p$ denotes an arbitrary point on the line. (b,c) Using the median inclinations of the two full tracks in Fig.~\ref{fig:pair}, we illustrate a hypothetical 10-pixel shift to the right. Gray dashes and solid teal lines show the positions before and after translation. Orange arrows span the perpendicular gaps.}
\znpair{
\znhead{III. From position to normal velocity}
We distinguish changes in the visible length of a ridge from motion of the underlying line by measuring the signed perpendicular distance from the image center to the extended line. We record its inclination separately.
\znsub{From the center to the line}
The image center is $\mathbf c=(47.5,27.5)$ pixels, with $x$ rightward and $y$ downward. We measure inclination $\theta$ clockwise from the positive $x$ axis. Lines rising to the right in Fig.~\ref{fig:projection} thus have negative inclinations. The unit tangent pointing right and its clockwise normal are
\begin{equation}
 \mathbf t=(\cos\theta,\sin\theta),\quad
 \mathbf n=(-\sin\theta,\cos\theta).
\end{equation}
Let $d$ be the signed normal distance from $\mathbf c$ to the foot $H$ and $u$ the signed distance along the line from $H$ to a point $\mathbf p$. The position of that point is
\begin{equation}
 \mathbf p(u)=\mathbf c+d\mathbf n+u\mathbf t,\qquad u_1\le u\le u_2 .
 \label{eq:segment}
\end{equation}
The limits $u_1,u_2$ locate the endpoints. Since $\mathbf n\cdot\mathbf t=0$, projection onto $\mathbf n$ eliminates $u$:
\begin{equation}
 d=\mathbf n\cdot(\mathbf p-\mathbf c).
 \label{eq:offset}
\end{equation}
Thus $d$ is independent of the point chosen on the line. It is positive if $H$ lies in the direction of $\mathbf n$ from the center and negative on the opposite side. It passes through zero as the line crosses the center.
}{
\znhead{Normal projection of a horizontal shift}
A horizontal translation leaves a horizontal line unchanged. For a vertical line, the magnitude of the normal displacement equals the full translation distance. The inclinations in Fig.~\ref{fig:projection}(b,c) lie between these limits.

For a rightward shift $\Delta x$ at fixed inclination, $\mathbf n$ stays fixed in Eq.~(\ref{eq:offset}) and $\mathbf p$ becomes $\mathbf p+(\Delta x,0)$. Subtracting the original offset gives
\begin{equation}
 \Delta d=\mathbf n\cdot(\Delta x,0)=-\Delta x\sin\theta .
 \label{eq:projection}
\end{equation}
The minus sign comes from the horizontal component of the normal. For the shallow line, the normal shift is $-10\sin(-16.0^\circ)\simeq 2.8$ pixels. The steep line at about $-52.9^\circ$ moves about 8.0 pixels along its normal. Reversing the inclination reverses the sign of $\Delta d$.
\znsub{Displacement per degree of rotation}
The inclination $\theta$ describes a line on the screen. The azimuth $\phi$ describes the specimen. If rotation by $\Delta\phi$ shifts a line horizontally by $\Delta x=V\Delta\phi$, then
\begin{equation}
 \frac{\Delta d}{\Delta\phi}=-V\sin\theta .
 \label{eq:speed}
\end{equation}
Velocities are expressed in pixels per degree of specimen rotation. Equation~(\ref{eq:speed}) is exact for translation at fixed inclination. Because the observed inclinations vary with azimuth, we measure each track's normal velocity independently and test how well a common $V$ accounts for the differences.
}

\znstartpage{5}{From single frames to tracks}
\znpic{.975}{190}{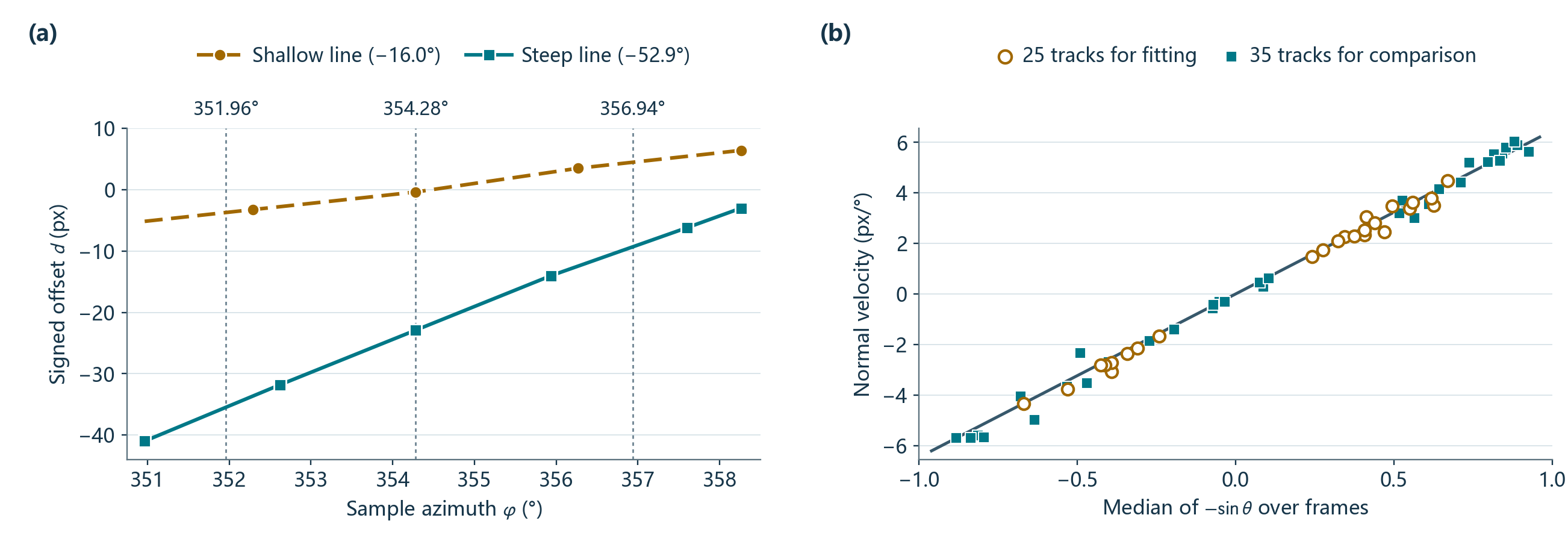}{motion}{Normal velocity and inclination. (a) Signed offsets from the image center while both lines are tracked. Symbols mark keyframes. Vertical guides mark the three azimuths in Fig.~\ref{fig:pair}. Angles in parentheses are median inclinations over each full track. (b) Each point gives one track's median $-\sin\theta$ and fitted change in signed distance per degree of rotation. The fit through the origin uses only the 25 initial tracks (circles). Squares show 35 additional tracks on the same specimen.}
\znpair{\zncompact
\znhead{Association and interpolation}
The first pass samples every second column and matches consecutive frames. Equal spacing along the line in the second pass gives steep segments comparable support. One-to-one matching uses recent normal velocity to bridge gaps of one frame, leaving the missed frame blank. Several tracks may represent one physical feature.

We describe each track by linear interpolation between keyframes. In the initial set we keep the slope, intercept and horizontal limits every sixth frame. In the additional set we use roughly every fifth frame. Both sets include the endpoints. Within two frames of each additional keyframe we fit local slopes for $\theta$ and $d$, adjust each observation to the keyframe and take the medians. We take local medians for both limits in $u$. We clip the result to the image. Intermediate frames also enter track selection.
\znsub{Control with randomized frame order}
The first pass yielded 84 tracks of at least seven frames. A mean of 43.78 tracks met this length criterion across 50 random permutations of the frames. We therefore added a sustained displacement requirement and other criteria (Appendix~A). The original order yielded 25 retained tracks, with 728 positions in 549 frames. None passed in any permutation. No track met the same criteria in a first pass on the 829 frames of the first rotation of (Bi,Sb)$_2$Te$_3$/Si(111) \cite{bst}.

The second pass linked 6,747 proposals into 172 sequences of at least six detections, retaining 35 tracks with 1,019 positions in 665 frames. The two sets use 152 and 249 keyframe segments to describe 1,747 segment positions. Of 1,083 frames, 878 contain a track, 603 have at least two and one has six.
}{\zncompact
\znhead{Estimating track velocities and a common shift}
Each curve in Fig.~\ref{fig:motion}(a) shows how a line's offset changes with azimuth. We fit a straight line to all frames $i$ of track $j$:
\begin{equation}
 d_i \simeq a_j+b_j\phi_i .
 \label{eq:track}
\end{equation}
The intercept $a_j$ is free. The least-squares slope $b_j$ measures normal velocity. We unwrap azimuth so that a change from $359^\circ$ to $1^\circ$ reads $359^\circ$ to $361^\circ$.

Inclination can vary along a track. We summarize the projection factor in Eq.~(\ref{eq:speed}) by its median. Each curve then supplies one point $(s_j,b_j)$ in Fig.~\ref{fig:motion}(b):
\begin{equation}
 s_j=\mathop{\rm median}_{i\in j}(-\sin\theta_i),\quad b_j\simeq V s_j .
 \label{eq:motion}
\end{equation}
We tested this relation after linking the segments. Translation along a horizontal line leaves its offset unchanged. The fit across tracks therefore passes through the origin. Giving the 25 initial tracks equal weight, we minimize $\sum_j(b_j-Vs_j)^2$. Setting its derivative to zero gives $\sum_j s_j(b_j-Vs_j)=0$, hence
\begin{equation}
 V=\frac{\sum_j s_j b_j}{\sum_j s_j^2}=6.468\speed .
 \label{eq:scale}
\end{equation}
\znsub{The two lines in Fig.~1}
Multiplying $V$ by the shallow and steep lines' projection factors (about 0.276 and 0.797) gives 1.78 and $5.16\speed$, versus measured slopes of 1.75 and $5.23\speed$. The shallow line contributed to the fit for $V$; the steep line belongs to the additional set. Figure~\ref{fig:pair} compares endpoints over a shared $4.97^\circ$. The slopes here use the full 68 and 23 frames, respectively.
}

\znstartpage{6}{Quantitative results and repeat scans of the same specimen}
\znpic{.99}{143}{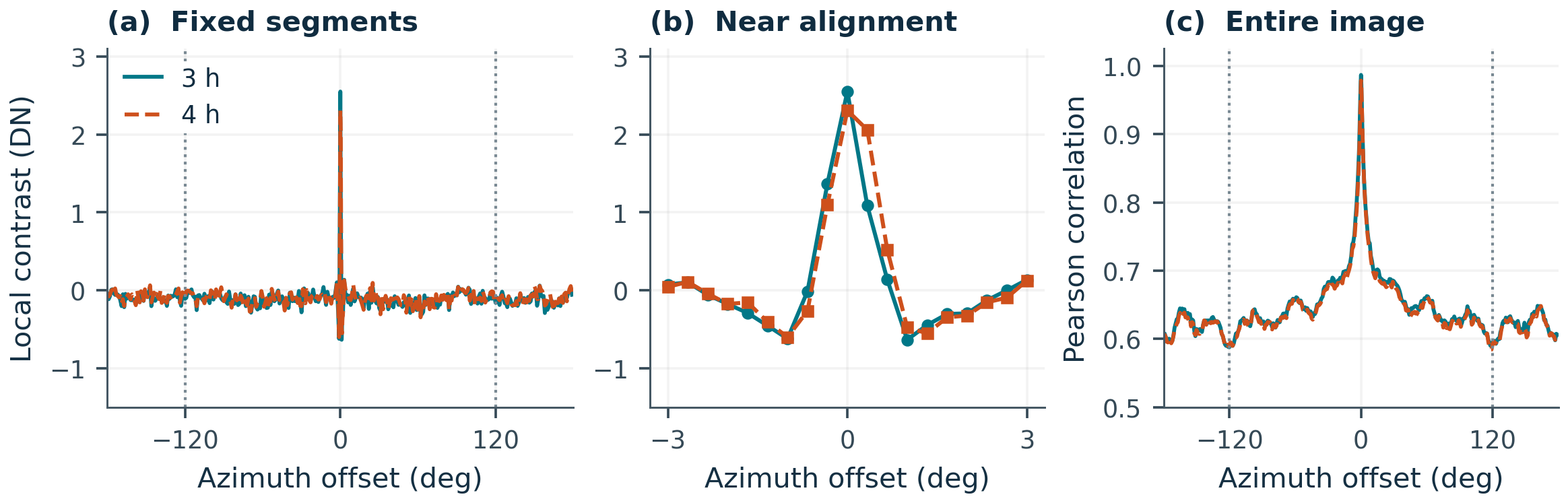}{offset}{Azimuthal dependence of ridge contrast at fixed coordinates. (a) Contrast at fixed coordinates of 35 additional tracks as the later scan is offset in azimuth. Medians in DN are taken within tracks, then across tracks. Dotted lines: $\pm120^\circ$. (b) Near zero offset. (c) Median full-image correlation over all matched frames, including those without tracks. No image registration.}
\znpair{\zncompact
\znhead{Testing the scale on 35 additional tracks}
With $V$ fixed at $6.468\speed$, the median absolute difference between $b_j$ and $Vs_j$ on the 35 additional tracks is $0.219\speed$. Fitting them separately gives $6.566\speed$. With the original $V$,
\begin{equation}
 R^2=1-\frac{\sum_j(b_j-Vs_j)^2}{\sum_j(b_j-\bar b)^2}=0.993 .
 \label{eq:r2}
\end{equation}
The numerator is the sum of squared prediction errors. The denominator is the corresponding sum for predictions based on the group mean $\bar b$. Here $R^2$ measures how much of the variation in normal velocity across these 35 tracks the projection model explains.

\znsub{Recurrence at fixed coordinates}
We fix the sampling segment at the coordinates measured in frame $i$ of the first scan. For each offset $\delta$ we select the frame nearest to $\phi_i+\delta$ in each later scan by circular distance, within $0.21^\circ$. We use bilinear interpolation at 35 evenly spaced points $\mathbf p_k$ over the inner 80\% of each segment. The mean intensity at offsets $\pm\mathbf a$, with $\mathbf a=3.2\mathbf n$ pixels, defines the local background $F_k$. The factor 255 converts the median intensity difference to DN:
\begin{align}
 F_k&=\tfrac12[I(\mathbf p_k+\mathbf a)+I(\mathbf p_k-\mathbf a)],\notag\\
 C_i(\delta)&=255\,\mathop{\rm median}_k[I(\mathbf p_k)-F_k],\label{eq:contrast}\\
 D_i&=C_i(0)-\tfrac12[C_i(-10^\circ)+C_i(+10^\circ)] .
 \label{eq:paired}
\end{align}
Equation~(\ref{eq:contrast}) uses normalized intensity $I$ from the frame matched at offset $\delta$, before opening, background subtraction or mask weighting. We extend the nearest boundary, round $C_i$ to 0.001 DN and require complete triplets. A positive $D_i$ indicates stronger local contrast at alignment than the mean of the two offsets. Other diffraction features may also satisfy this condition.
}{\zncompact
\znhead{Contrast at fixed positions}
Table~\ref{tab:check} counts one position per segment per frame. These counts include dependent observations from adjacent frames and from multiple segments in the same frame. Pooled over all positions in the additional set, median contrasts at $0^\circ,-10^\circ,+10^\circ$ were 2.590, 0.061, 0.101 DN at 3~h and 2.376, 0.108, 0.154 DN at 4~h. Every track had positive median $D_i$ in both scans. In the additional set, three nearly horizontal tracks accounted for all 11 cases of $D_i\leq0$ at 3~h and eight of the nine at 4~h.
\par\vspace{6pt}
{\smtype\noindent\refstepcounter{table}\label{tab:check}\textbf{TABLE~\thetable.}\enspace
 Column three counts positions with $D_i>0$ among complete triplets. At 4~h, seven initial and four additional positions lacked one of the three matches. Last column: median and quartiles of track medians (DN).\par
\vspace{3pt}\setlength{\tabcolsep}{1pt}\renewcommand{\arraystretch}{1.22}
\noindent\begin{tabular*}{\linewidth}{@{\extracolsep{\fill}}lcrr@{}}
\hline
 Set&Scan&$D_i>0$/total&Median [quartiles]\\ \hline
 Initial&3 h&724/728&3.13 [2.68, 3.33]\\
Initial&4 h&717/721&3.01 [2.32, 3.42]\\
Added&3 h&1008/1019&2.47 [1.89, 3.13]\\
Added&4 h&1006/1015&2.26 [1.66, 2.76]\\\hline
\end{tabular*}\par}\vspace{5pt}
\znsub{Offset scan and full-image control}
To give long and short tracks equal weight, we first take the median within each track. We scan in $1^\circ$ steps, using $1/3^\circ$ steps within $\pm3^\circ$. Both contrast curves peak at zero offset. At $0^\circ,-120^\circ,+120^\circ$ the additional set gives 2.55, $-0.11$, $-0.16$ DN at 3~h and 2.31, $-0.10$, $-0.13$ DN at 4~h. At the symmetry-related offsets of $\pm120^\circ$, contrast at the original coordinates is close to zero. Separating the effects of miscut, mounting and projection would require independent calibration.

The median full-frame Pearson correlation also peaks at alignment (0.987 and 0.978). Full-frame similarity provides a measure of alignment. Individual tracks also yield local contrast and signed velocities.
}

\znstartpage{7}{Interpolation and limits of the drift model}
\znpair{\zncompact
\znhead{IV. Interpolation and extrapolation tests}
At matched positions between keyframes in the later scans, we compared linear interpolation with sampling at the preceding keyframe coordinates. In the initial set, median contrasts for interpolated and fixed coordinates were 3.03 and 0.13 DN at 3~h and 2.88 and 0.54 DN at 4~h, respectively. Interpolation gives higher contrast at 544/576 and 497/572 positions, respectively.

In the additional set, 590/770 and 556/768 positions favor interpolation. Relative to framewise fits in the first scan, median paired gains are 0.055 and 0.047 DN. Keyframes give a compact trajectory with similar local contrast to the framewise fits.
\vspace{3pt}
\znpic{1}{206}{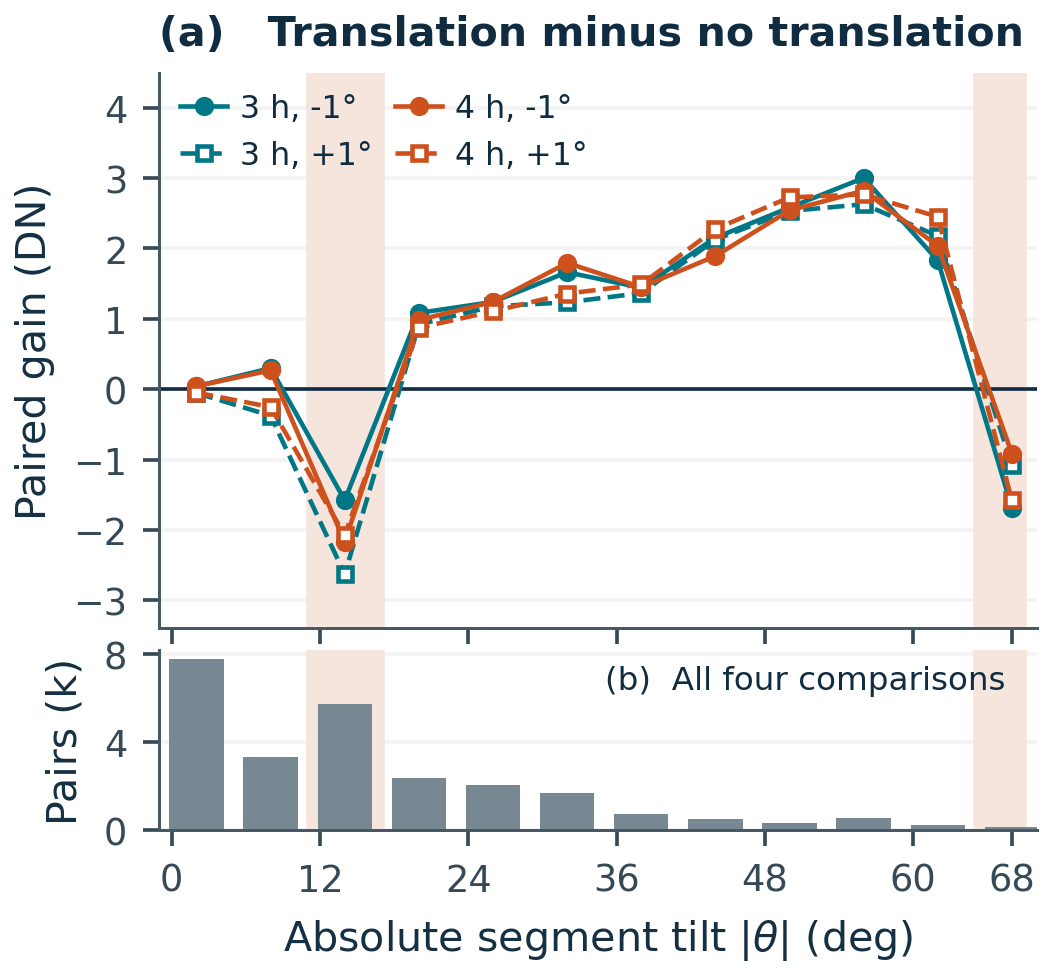}{transport}{Single-frame candidates before linking, at azimuths about $1^\circ$ away. (a) Median per-proposal gain over leaving the line in place, in $6^\circ$ bins of absolute tilt. Shaded bins lose contrast for both shifts in both scans. (b) Counts pooled over recordings and shifts, in thousands. The last bin contains only $66^\circ$ and $68^\circ$.}
\znsub{Physical interpretation of the horizontal shift}
For a pinhole projection with distance $f$ and horizontal angle $\beta$, the offset from the optical axis is $x=f\tan\beta$. Near $\beta=0$, $\tan\beta\simeq\beta$ in radians, so the shift is approximately $f\,\Delta\beta$. Dividing by the change in specimen azimuth $\Delta\phi$ in degrees gives $V\simeq f\,\Delta\beta/\Delta\phi$. Near the optical axis, ridges move at similar horizontal speeds if their outgoing directions change at similar rates with azimuth. Inferring $f$ from $V$ requires an independent estimate of this angular ratio. A test on another specimen should fix the selection rules in advance and calibrate the screen independently.
}{\zncompact
\znhead{Dependence of the contrast change on inclination}
We tested the horizontal shift model on all 6,747 candidate segments from the second search before linking them across frames. For each proposal, we chose a later frame near $\phi_i\pm1^\circ$ and translated the two endpoints horizontally by $V$ times the actual signed angular increment. We also tested no shift and the opposite displacement. We kept the contrast values at full precision and required all sampling points for all three methods to lie within the image. The four comparisons retained 6,372 and 6,269 proposals at 3~h and 6,229 and 6,388 at 4~h, in order of negative and positive shift.

Median contrast was higher for predicted than for reversed translation in all four comparisons. Against no translation the median paired changes were $+0.094$, $-0.109$, $+0.058$ and $-0.061$ DN, respectively. Grouping by inclination after the comparison revealed a pronounced dependence (Fig.~\ref{fig:transport}).

Proposals at $12^\circ$--$16^\circ$ lost contrast in all four comparisons. Bins from $18^\circ$ through $64^\circ$ gained contrast, followed by a loss in the sparsely populated $66^\circ$--$68^\circ$ bin. A different population of bright structures with similar local profiles could contribute to the losses.
\znsub{Contribution of rotation to local normal velocity}
For a line rotating about the foot of the perpendicular, the pivot is stationary but other points move at speeds proportional to their distance from it. Let primes denote derivatives with respect to azimuth $\phi$. In Eq.~(\ref{eq:offset}), $\mathbf c$ is fixed but both the normal and a point $\mathbf p$ on the line can move:
\begin{equation}
 d'=\mathbf n\cdot\mathbf p'+\mathbf n'\cdot(\mathbf p-\mathbf c).
\end{equation}
With $\theta$ in radians, $\mathbf n'=(-\cos\theta,-\sin\theta)\theta'=-\mathbf t\,\theta'$. Equation~(\ref{eq:segment}) gives $\mathbf t\cdot(\mathbf p-\mathbf c)=u$, hence
\begin{equation}
 d'=\mathbf n\cdot\mathbf p'-u\theta'.
 \label{eq:turn}
\end{equation}
A point's normal velocity is thus $d'+u\theta'$. At fixed inclination all points share the same normal velocity. When the line turns, the contribution from rotation grows with distance from the foot. At 20 pixels from the foot, a $6^\circ$ turn about the foot alone contributes about $20\times6\pi/180\simeq2.1$ pixels of normal motion to first order. The steep ridge in Fig.~\ref{fig:transportcheck} turns by this angle. As the line turns, the change in offset depends on the choice of origin. Equation~(\ref{eq:turn}) gives the normal component of a point's velocity. Recovering its full velocity also requires the tangential component.
}

\znstartpage{8}{Selection, local brightness and extrapolation}
\znpic{.94}{250}{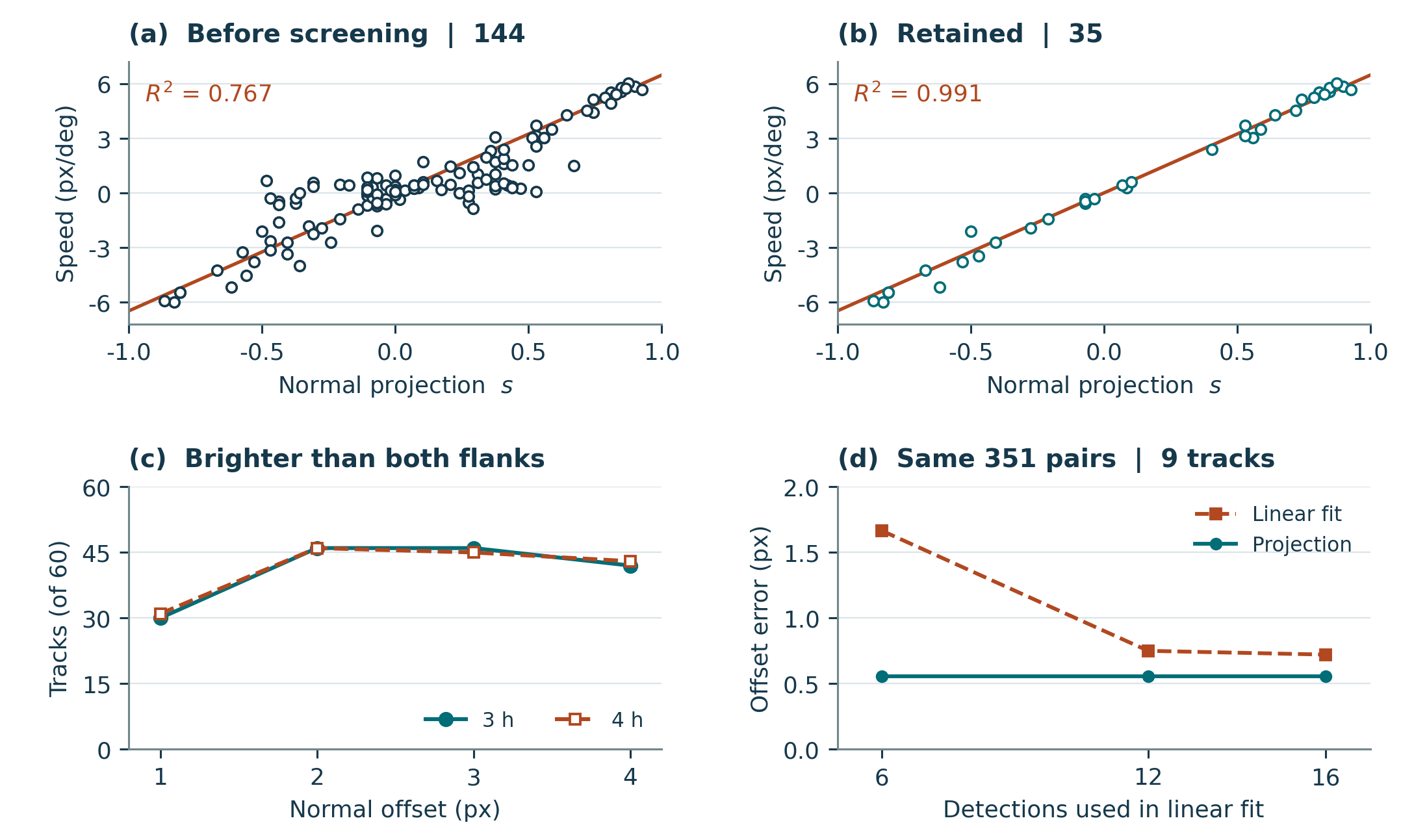}{controls}{(a,b) Normal velocity versus projection factor before interpolation for 144 second-pass tracks after excluding overlaps with the initial set and the 35 retained after screening. Orange lines: fit to the 25 initial tracks. (c) Number of tracks out of 60 brighter at the original position than on both sides at fixed azimuth. (d) Prediction errors 15 frames ahead for 351 pairs from nine tracks. Projection uses only the starting frame, giving the same error for all three windows.}
\znpair{\zncompact
\znhead{Motion before screening}
Of the 172 second-pass sequences, 28 overlapped the initial set. Applying $V=6.468\speed$ to the other 144 gives $R^2=0.767$. Several inclined ridges in Fig.~\ref{fig:controls}(a) have near-zero normal velocities.

We screened tracks for motion and local contrast in the first scan and checked for recurrence at matching azimuths in the second. Visual review excluded one track and shortened two (Appendix~A). The 35 retained tracks give $R^2=0.991$, rising to 0.993 after interpolation. The other 109 give 0.237. Screening favors steadily moving ridges and thus changes the distribution of velocities. Interpolation makes little difference to the fit.

Opposite inclinations predict opposite signs. Taking absolute values of both measured and predicted rates still gives $R^2=0.972$ for the added tracks. With the same links and $V$, the single-frame detections before interpolation give 0.991 for signed velocities and 0.964 for magnitudes.
\znsub{Intensity profiles normal to the line}
Unlike the test in Table~\ref{tab:check}, we fix the azimuth and shift the sampling line by 1 to 4 pixels along either normal direction. For each side we compute the median of 35 center-minus-side intensity differences over the inner 80\% of the segment. We take the smaller margin per frame, positive only if both sides are dimmer, then its median per track. Requiring all samples to lie within the image leaves 1,740 and 1,734 positions at 3 and 4~h.
}{\zncompact
 At two pixels, 46 of 60 tracks have a positive margin in each scan, 44 in both. At one pixel the counts fall to 30 and 31. A broad ridge, a background gradient or a small shift between scans can make one side brighter. Table~\ref{tab:check} compares contrast at one position across three azimuths. Figure~\ref{fig:controls}(c) compares the ridge with its flanks at one azimuth.
\znhead{Extrapolation error and observation window}
We compare offsets 15 frames apart on additional tracks before interpolation. For projection we use the starting tilt and $6.470\speed$, omitting the shallow example in Fig.~\ref{fig:pair} from calibration. Thus $\widehat d_{i+15}=d_i-V\sin\theta_i\,(\phi_{i+15}-\phi_i)$. Alternatively, we fit $d$ against $\phi$ by least squares with an intercept over the latest 6, 12 or 16 detections through the starting frame and extrapolate to the same target. Both use links established from the full scan.

Requiring 16 observations up to and including the starting frame leaves 351 frame pairs on nine tracks. Relative to the target frame's detection, we take median absolute errors within tracks, then across tracks. As the window grows, the error falls from 1.67 to 0.75 and 0.72 pixels, compared with 0.56 for projection. On these long tracks the advantage of using inclination is greatest when little recent history is supplied.
}

\znstartpage{9}{Apparent junctions and track endpoints}
\znpic{.98}{126}{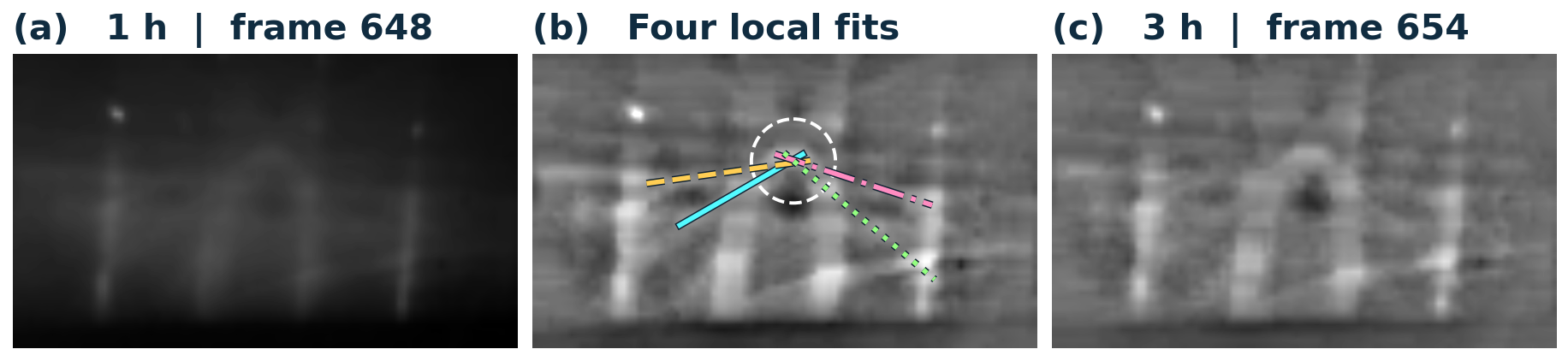}{junction}{Four ridges appear to meet. This example is separate from the 60 tracks. (a) Source frame at $29.43^\circ$. (b) The four segment fits on the residual; the dashed circle encloses the eight-pixel exclusion zone. (c) Unmarked residual at the matched azimuth in the 3~h recording. The residual panels use the same window as Fig.~\ref{fig:pair}. Adapted from Turowski and Wojnar \cite{data}, CC BY 4.0.}
\znpair{
\znhead{An apparent four-arm junction}
A search for three concurrent long tracks found no event with pairwise angular separation of at least $7^\circ$, span of at least $23^\circ$, maximum normal residual of 1.6 pixels and extrapolation of at most 7 pixels, with $4<x<91$ and $4<y<51$. We therefore inspected short-lived combinations separately, selecting six windows by candidate position and orientation.

Figure~\ref{fig:junction} shows one window. At frame 648 the four directions are $-30^\circ$, $-8^\circ$, $18^\circ$ and $40^\circ$. With all lines fixed, minimizing the sum of squared normal distances gives a point at $(49.23,19.83)$ pixels with a maximum residual of 0.36 pixel.
\znsub{Excluding the central intensity}
We sampled 39 points per arm, discarded those within eight pixels of the fitted point and used the remaining points in Eq.~(\ref{eq:contrast}). In the 3~h recording, all four arms were brighter than the mean of their flanks outside the exclusion zone, with contrasts of 1.91, 2.10, 2.43 and 2.16 DN, respectively. The arms might trace different parts of curved bands. Assigning a zone axis would require indexed band geometry and a calibrated projection.
\znsub{Loss of contrast near the end of the shallow track}
Of the 728 positions in the initial set, four did not exceed the mean contrast at the two $10^\circ$ offsets at 3~h. All four lie on the shallow ridge in Fig.~\ref{fig:pair}, at source frames 557--560. At the position corresponding to frame 558 the local contrast relative to the mean flank intensity is $-2.67$ DN.
}{
\znhead{Localization and visibility at track endpoints}
The shallow track extends to frame 561. Its mean velocity agrees with the horizontal shift model, although local contrast declines near the end of the track in the later scan. The discrepancy could reflect a localization error in the first scan or a change in the ridge between scans.

An observer inspecting the initial 25 tracks judged the overlays to follow visible ridges closely. Review of the 35 additional tracks is incomplete. Selection favors smooth motion. Faint, curved or short-lived ridges and branches at crossings may be missed; one ridge can yield several tracks. Measuring recall will require independent annotations on unmarked recordings from other growth runs.
\znsub{Position and inclination errors}
The steep line in Fig.~\ref{fig:pair} illustrates a distinct source of error. A segment translated at fixed inclination can intersect the observed ridge near its midpoint. If their inclinations differ, the separation increases with distance from the intersection. Figure~\ref{fig:transportcheck} compares normal displacement and inclination separately.
}

\znstartpage{10}{Geometric constraints on diffraction fits}
\znpic{.99}{220}{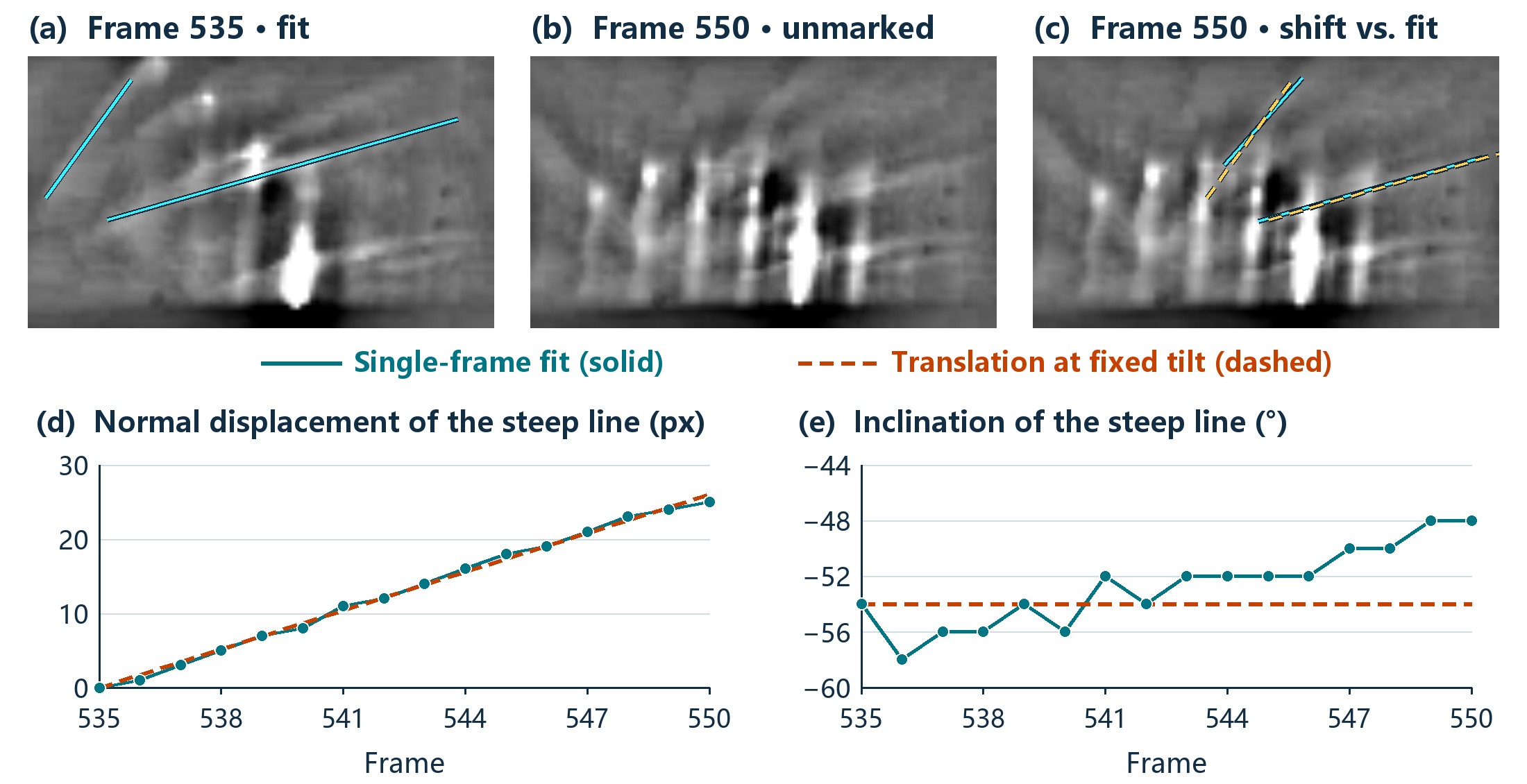}{transportcheck}{Translation at fixed inclination approximates the observed normal displacement of the steep ridge, whose measured inclination changes by $6^\circ$. (a) Two single-frame fits at frame 535. (b) Frame 550 after background subtraction. (c) Fits in frame 550 (solid) and translated segments from frame 535 (dashed). (d,e) Normal displacement and inclination of the steep line. Here we use framewise fits before interpolation. Figure~\ref{fig:pair} uses tracks interpolated between keyframes. Image credit as in Fig.~\ref{fig:pair}.}
\znpair{\zncompact
\znhead{Errors in predicted displacement and inclination}
Excluding the shallow line leaves 24 initial tracks and a scale of $6.470\speed$. Neither example enters this fit. Translating the frame 535 fits to frame 550 at fixed inclination gives 26.0 pixels of normal displacement for the steep ridge, close to the 25.0 from the framewise fits. Its inclination changes from $-54^\circ$ to $-48^\circ$. The shallow ridge remains near $-16^\circ$ at both ends, with a predicted displacement of 8.9 pixels and a measured displacement of 8.6 pixels.

Detections 15 frames apart gave 567 pairs on 21 of 35 added tracks. The 16-point history in Fig.~\ref{fig:controls}(d) restricted this to 351 pairs on nine tracks. We took median absolute errors in $d$ relative to the target fit within tracks, then across tracks. Translation reduced this error from 13.0 pixels for a stationary line to 0.76 pixels, improving 20 of 21 tracks. The corresponding absolute tilt error was $2^\circ$, one search step.

Pairs overlap and use links from the full scan. Lines at similar distances from the image center can differ in inclination. Changes in projection, visibility along a curved arc and fitting noise can all affect the measured tilt.

\znsub{Predicting the reappearance of faint ridges}
Prior images and diffraction calculations could predict where a faint ridge reappears after fading near a strong streak. A test on withheld raw frames would compare the contrast accumulated along the predicted path with that along displaced paths.
}{\zncompact
\znhead{V. Conclusions and outlook}
Tracking ridges during azimuthal rotation of ZnSe resolved individual Kikuchi lines within a single segmented region (Fig.~\ref{fig:compare}). For the steep line in Fig.~\ref{fig:transportcheck}, the model predicted a normal displacement of 26.0 pixels compared with the measured 25.0 pixels. The measured inclination changed by $6^\circ$. The offset tracks the position of the ridge, while the change in inclination measures its rotation on the screen.

\znsub{Fitting calculated bands to measured tracks}
After calibrating the screen and rotation axis, we could calculate Kikuchi band envelopes for candidate ZnSe planes at the experimental beam energy and incidence angle. For each visible arc we would test the two band edges and the midline separately. We could then fit a common crystal orientation to the positions and inclinations of several lines over one azimuth range. With that orientation and the assignments fixed, we would test the predicted position and tilt of each line over a different range.

\znsub{Azimuth selection for automated RHEED analysis}
When two candidate planes give nearly coincident projections, the fit could identify the azimuth of greatest separation within the field of view. An automated system could rotate the specimen to that azimuth and acquire a new pattern to test both assignments against the measured line positions and inclinations.
}

\znstartpage{11}{Data, acknowledgments and appendices}
\znhead{Data and acknowledgments}
{\zncompact\noindent
 We thank B. Turowski and P. Wojnar for sharing the ZnSe sequences and framewise azimuths \cite{data}, which allowed us to compare the same azimuths across scans. The (Bi,Sb)$_2$Te$_3$ data are from Ref.~\cite{bst}. All experimental images use the ZnSe record under \href{https://creativecommons.org/licenses/by/4.0/}{CC BY 4.0}, with frame selection, intensity mapping, enlargement, residual filtering and overlays as indicated. Appendix~\hyperref[app:movie]{B} links the movies. The ancillary README details first-pass scoring. Model weights are not included. Codex assisted with code, analysis, figures and writing; Claude assisted with editorial review. We acknowledge support from the State Key Laboratory of Quantum Functional Materials, Southern University of Science and Technology.\par}
\par\vspace{8pt}{\color{sea}\hrule height .55pt}\vspace{4pt}
\pdfbookmark[1]{Appendix A. Search and screening}{appA}
\phantomsection\label{app:settings}
\znhead{Appendix A. Search and screening}
\znpair{\zncompact
 On the residual image the second search scans $\theta=-68^\circ,\ldots,68^\circ$ in $2^\circ$ steps, integer $d$ from $-51$ to 51 pixels, and $u$ from $-54$ to 54 in steps of 1.5 pixels. The intensities $c,l,r$ (DN) are sampled on the line and at offsets of $\pm3.4$ pixels along its normal, respectively. In the empirical score $e$, $q$ discounts unequal flanks, $w$ suppresses streaks and $k$ weights Kikuchi support. We clip to the indicated bounds:
{\small
\begin{align}
 q&=\operatorname{clip}_{[-0.65,1]}
  [(c-(l+r)/2-0.16|l-r|)/4.3],\\
 w&=m(1-0.89P_S),\qquad k=0.64+0.36P_K,\\
 e&=wk\operatorname{clip}_{[-0.47,0.68]}(q-0.23)-0.03(1-w).
\end{align}
}
The mask $m$ equals one for $3\le x\le92$, $4\le y\le51$ and zero elsewhere. The interval maximizing the sum of $e$ must have at least 15 samples, score $\ge2.25$, mean $w\ge0.56$ and at least 53\% of points with $q>0.24$ and $w>0.32$. We select local maxima in a $5\times5$ neighborhood in $(\theta,d)$, suppress neighbors within $8^\circ$ and less than four pixels in $d$, and retain up to 16 proposals per frame.
\znsub{Association cost}
For a gap of $g=1$ or 2 frames, $\Delta d,\Delta\theta$ denote changes since the last detection. We estimate $v$ (pixels/frame, initially zero) from the first and last of up to four recent offsets. At the overlap midpoint $u_m$, Eq.~(\ref{eq:turn}) gives the first-order gap $a=\Delta d+u_m\Delta\theta_{\rm rad}$. Matching requires at least nine pixels of overlap, $|\Delta\theta|\le6^\circ$, $|\Delta d|\le3.1g$ and $|a|\le3.6g$. One-to-one matching minimizes the sum of these empirical costs:
{\small
\begin{equation}
 |a-gv/2|+0.32|\Delta\theta_{\rm deg}|+
 0.27|\Delta d-gv|+1.65(g-1).
\end{equation}
}
We reject assigned pairs with costs of 5.2 or more.
}{
\zncompact
\znsub{Additional set}
We excluded overlaps with the initial set (directions within $9^\circ$, projected overlap at least five pixels and transverse separation below four pixels at its midpoint). We discarded one track and trimmed two on visual review (ancillary files). We required at least eight detections, fitted travel $\ge6$ pixels, residual standard deviation $\le1.2$ pixels and tilt standard deviation $\le5^\circ$. Tracks with absolute median tilt below $8^\circ$ required at least 20 detections. Before interpolation, median source contrast had to exceed 1.45 DN. In the second scan, median matched contrast had to reach 1 DN, median $D_i$ in Eq.~(\ref{eq:paired}) at least 0.8 DN and $D_i>0$ at 78\% or more of all detections before interpolation. Incomplete triplets count only in the denominator.
\znsub{Initial set}
In the initial pass we scanned absolute tilts from $8^\circ$ to $60^\circ$ in $2^\circ$ steps. We sampled lines $y=k(x-48)+b$ by column at two-pixel intervals. We kept up to four segments per frame, each spanning at least 20 columns, with vertical flank offsets of $3.3\sqrt{1+k^2}$ pixels. Consecutive detections required horizontal overlap of at least 12 pixels, tilt difference at most $6^\circ$ and vertical separation at the overlap midpoint at most 3.5 pixels. Retention required at least 12 consecutive frames, net change of at least ten pixels in $(b-27.5)/\sqrt{1+k^2}$ and net change at least 60\% of total travel. For $x=47.5$ instead of 48, Eq.~(\ref{eq:offset}) gives $d=(b-27.5-0.5k)/\sqrt{1+k^2}$ for the final analysis.
}
\par\vspace{8pt}{\color{sea}\hrule height .55pt}\vspace{4pt}
\pdfbookmark[1]{Appendix B. Supplementary movies}{appB}
\phantomsection\label{app:movie}
\znhead{Appendix B. RHEED patterns over one full rotation of ZnSe}
\znpair{\zncompact
\znsub{S1. Track positions at matching azimuths}
The 3~h sequence spans $360.09^\circ$ in 1,087 frames. The overlays use the original 1~h coordinates at matching azimuths without redetection. Of these frames, 878 have overlays, 205 have a match but no retained segment, and four have no match.
}{\zncompact
\znsub{S2. The scan used to track the lines in Fig.~1}
The 1~h scan spans $358.79^\circ$ in 1,083 frames. Frames 535, 542 and 550 in Fig.~\ref{fig:pair} correspond to frames 541, 548 and 556 of S1. Both movies show all frames in the published sequences at 15 frames per second.
}

\znstartpage{12}{Appendix B (continued) and references}
{\bodytype\noindent
 The center panel of Movie S1 shows the background-subtracted images. The right panel overlays segments from the first scan. Frame 740 contains six overlaid segments and an untracked ridge at lower right.\par}
\vspace{5pt}
\renewcommand{\theHfigure}{B.\arabic{figure}}
\renewcommand{\thefigure}{B\arabic{figure}}\setcounter{figure}{0}
\znpic{.985}{338}{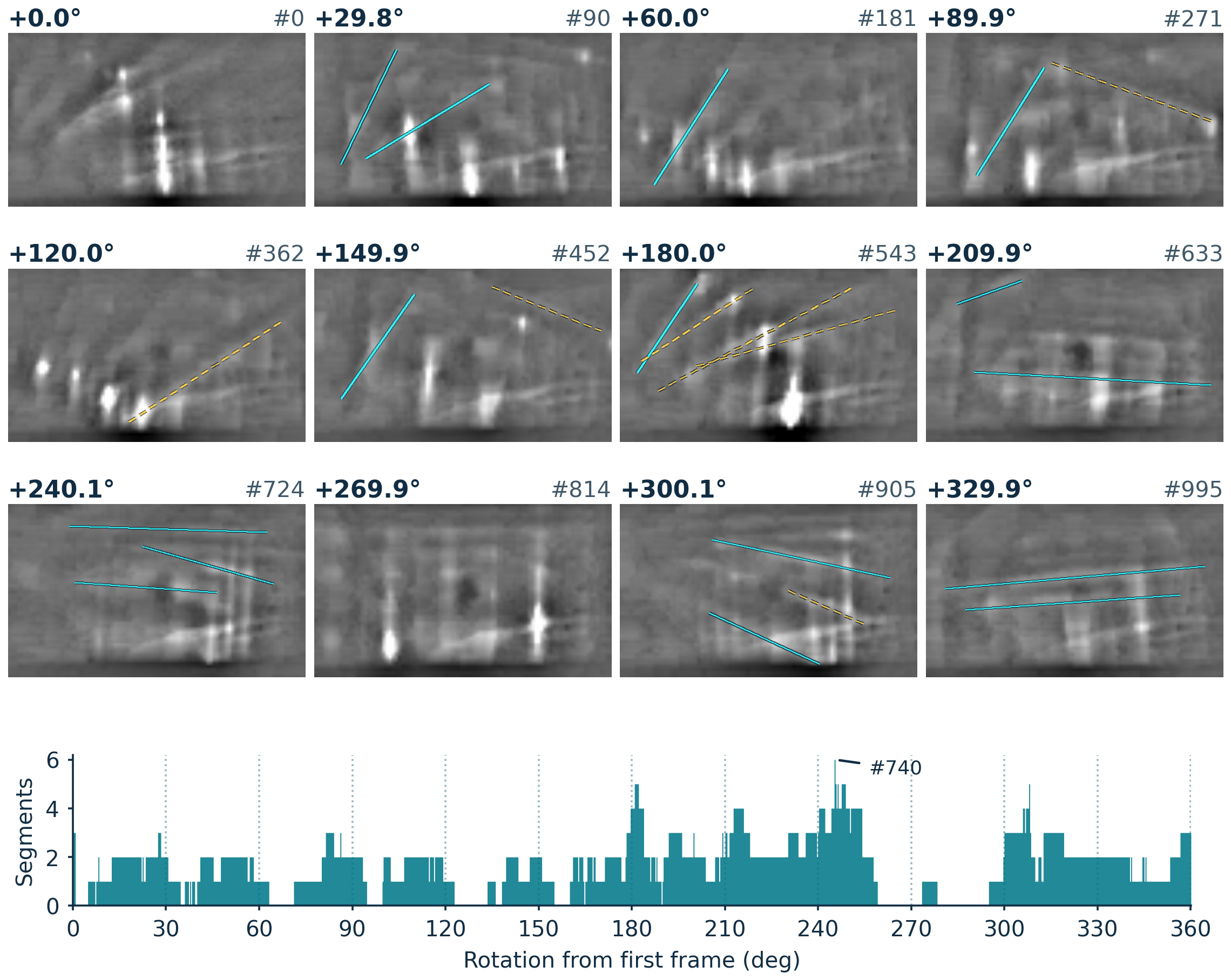}{rotation}{A full turn in the 3~h scan. Frames sampled about every $30^\circ$ are ordered left to right, then top to bottom. Labels give rotation from the first frame and zero-based frame index. Below: number of overlaid segments per frame. Yellow dashes: initial set; solid cyan: additional set. Unmarked frames can contain Kikuchi lines. Image credit and license as in Fig.~\ref{fig:coverage}.}
\vspace{2pt}
{\smtype\noindent
\textbf{\href{https://rheedkikuchi.github.io/ZnSe-Kikuchi/}{Watch online}}\qquad\href{https://github.com/rheedkikuchi/ZnSe-Kikuchi}{github.com/rheedkikuchi/ZnSe-Kikuchi}\qquad
\href{https://github.com/rheedkikuchi/ZnSe-Kikuchi/archive/refs/tags/v0.3.zip}{Download movies, tracks and rendering code (ZIP)}\par
\vspace{3pt}The extracted v0.3 archive includes a frame viewer (\texttt{index.html}). The paper's \texttt{anc/README.txt} lists sequence names, dataset indices for Fig.~1, track IDs for the illustrated lines and manual edits. The script \texttt{anc/check.py} reproduces the main comparisons from the tables without model weights.\par}
\par\vspace{8pt}{\color{sea}\hrule height .55pt}\vspace{2pt}
\pdfbookmark[0]{References}{references}
\renewcommand{\bibsection}{\znhead{References}}
\renewcommand{\bibfont}{\fontsize{9}{10.8}\selectfont}
\setlength{\bibsep}{2pt}


\begin{thebibliography}{9}
\bibitem{data} B. Turowski and P. Wojnar, RHEED dataset: ZnSe on GaAs(111)A, \href{https://doi.org/10.5281/zenodo.25519803}{Zenodo, doi:10.5281/zenodo.25519803} (2026).
\bibitem{horio} Y. Horio, Kikuchi patterns observed by new astrodome RHEED, \href{https://doi.org/10.1380/ejssnt.2006.118}{e-J. Surf. Sci. Nanotechnol. \textbf{4}, 118--123 (2006)}.
\bibitem{weng} L. Weng, H. Huang, Z. Zhang, and G. Wang, Localization of candidate Kikuchi regions in RHEED images: visibility and annotation boundaries, \href{https://arxiv.org/abs/2610.11232}{arXiv:2610.11232} (2026).
\bibitem{khaireh} A. Khaireh-Walieh, A. Arnoult, S. Plissard, and P. R. Wiecha, Data-driven azimuthal RHEED construction for in situ crystal growth characterization, \href{https://doi.org/10.1021/acs.cgd.5c00368}{Cryst. Growth Des. \textbf{25}, 7438--7445 (2025)}.
\bibitem{cdte} B. Turowski \textit{et al.}, Neural RHEED alignment with limited training data during CdTe MBE growth, \href{https://arxiv.org/abs/2607.24467}{arXiv:2607.24467} (2026).
\bibitem{transfer} B. Turowski, Z. Kopacz-Maj, W. Zaleszczyk, P. Wojnar, T. Wojtowicz, and M. M. Wysoki\'nski, Material and chamber transferability of an unsupervised neural azimuth estimation framework calibrated with a single labeled RHEED video, \href{https://arxiv.org/abs/2612.36811}{arXiv:2612.36811} (2026).
\bibitem{bst} B. Turowski, Z. Kopacz-Maj, and W. Zaleszczyk, RHEED dataset: (Bi,Sb)$_2$Te$_3$ on Si(111), \href{https://doi.org/10.5281/zenodo.25519504}{Zenodo, doi:10.5281/zenodo.25519504} (2026).
\end{thebibliography}
\end{document}